# Cellular programmes sense their own loss across perturbation atlases

Kevin Perez[1,2]

[1] Institute of Oncology Research, Bellinzona, Switzerland
[2] Faculty of Biomedical Sciences, Università della Svizzera italiana, Lugano, Switzerland
Correspondence: Kevin Perez, kevin.perez@ior.usi.ch

## Abstract

Perturbation atlases are the training data and the test for models that predict how cells respond to perturbations not yet seen, but which structure in them makes prediction possible is unclear. Most genes appear twice in such an atlas: as a row, the gene's transcript responds to other perturbations; as a column, its own perturbation changes every transcript. We asked whether the row predicts the column, in yeast deletion transcriptomes and proteomes, human CRISPRi Perturb-seq in two cell lines and whole-animal RNAi in *C. elegans*. After masking the perturbed locus, removing shared stress and growth axes, and comparing with a random predictor and independent replicates, a gene's row predicts its own perturbation profile. The effect reaches 20 to 38% of a replicate screen in K562 and is concentrated in functional programmes. It survives cell-cycle and developmental controls and carries from yeast transcripts to proteins measured in another laboratory, but it does not extend to genes whose loss the cell absorbs, or to drugs. Two mechanisms produce it: members of a programme respond alike and, when lost, act alike; and some programmes sense their own loss, as when HSPA5 knockdown induces the unfolded protein response. Programmes differ in sign: the proteasome is induced when a subunit is lost in all four readouts, whereas the small ribosomal subunit falls in both human lines, and the sign is not conserved across species. In a benchmark, ridge regression on GO annotation of the target beat expression-trained predictors and made the target's own row redundant, so benchmarks should report skill by programme and against an annotation baseline.

## Introduction

Building a virtual cell has become an explicit goal: a model that predicts, in silico, how a cell responds to perturbations that have not been made [1]. Mechanistic whole-cell models first showed that genotype-to-phenotype prediction could be attempted for a whole cell [2]. Recent proposals centre on AI models trained on large single-cell and perturbation datasets [1]. For yeast, a recent blueprint proposes a virtual yeast assembled from eight function-centred modules spanning genetic, metabolic and structural systems. In that design, AI tools are coordinated by a language-model layer and refined through closed-loop experiments [3].

Whatever the architecture, predicting perturbation responses is the shared test. The Virtual Cell Challenge frames it as a Turing test for the virtual cell [4]. Its 2025 edition held out perturbations in one cell line, and its 2026 edition held out whole cell lines [5].

The data for that test are perturbation atlases, which now measure the transcriptome after removing or silencing thousands of genes one at a time, in yeast [6] and in human cells [7]. Many models are trained on them to predict the effect of perturbations not yet made [8–10], alongside the older use of grouping perturbations with similar effects to infer gene function [11].

How well these models do is contested. Simple linear baselines match or beat deep-learning models at predicting held-out perturbations [12], and much of the apparent skill comes from systematic variation shared by all perturbations [13]. With calibrated metrics, however, deep models can pull ahead [14].

One of the strongest baselines places an unseen perturbation through the target gene's own expression pattern across the training perturbations [12]. None of these studies asks why that pattern should carry information about the gene's own perturbation, or which biological structure makes held-out perturbations predictable at all. A virtual cell will be judged on that structure, so it needs to be measured directly.

Here we name and measure one such property. In a perturbation matrix, a gene that is both measured and perturbed appears twice. Its row records how its transcript responds when other genes are perturbed, and its column records what perturbing it does to every transcript. If the row predicts the column, a gene's response to the rest of the cell says what its own loss will do. We call this reciprocity.

Two kinds of biology could produce reciprocity. The first is shared programmes: genes that work together are co-regulated, so their rows are similar, and losing any of them disturbs the same process, so their columns are similar. The second is self-loops, in which a programme senses its own loss and responds to it. Proteasome dysfunction induces proteasome genes through Rpn4 in yeast [15] and NRF1 in human cells [16]. Loss of ER chaperones triggers the unfolded protein response (UPR), which induces them [17,18]. Loss of tRNA synthetases triggers the integrated stress response [7], amino-acid starvation induces the yeast Gcn4 regulon [19], and sterol depletion induces sterol synthesis [20].

Each of these loops is known on its own, and Replogle et al. list several as recognised programmes in their atlas [7]. In yeast, compensation through gene dosage is rare in general [21,22]. Where it occurs, it is often post-translational [22] or limited to paralog backup [23,24]. Whether perturbing a programme member generally moves its own programme, and in which direction, has not been measured across a genome. Here we measure it across three organisms and two readouts, in five perturbation atlases (Fig. 1a).

# Results

## A gene's row predicts its own perturbation

The test held out a perturbation g (10-fold cross-validation) and found training perturbations whose genes have rows like g's. Row similarity was the correlation computed over training columns only. g's profile was then predicted as the similarity-weighted mean of the 150 most similar training columns (Fig. 1b,c).

Three controls guard against trivial agreement. First, the perturbed gene and every gene within 10 kb (yeast) or 50 kb (human) were masked from training columns and from scoring; in the worm, the mask was the target, every gene in its operon and genes within 1 kb. This removes the deleted or silenced transcript itself, deletion-cassette effects on neighbours, CRISPRi spreading to nearby promoters and RNAi of co-transcribed operon partners. Second, the top K principal components of the training residuals were projected out of both prediction and measurement. These shared axes carry the slow-growth and stress responses that many perturbations trigger [25]. Named by the genes that load most on them, the first axes are growth against the environmental stress response, respiration and mating in yeast; ribosomal proteins, chaperones and mitochondrial transcripts in K562; and proliferation against p53 and stress, proteotoxic stress and the ribosome in RPE1; and in the worm, innate immunity against the proteasome, translation against fatty-acid metabolism, and the cuticle against the unfolded protein response (Fig. 1d). The top ten carry 52%, 39%, 48% and 59% of the variance. Along them, unrelated knockouts look alike or opposite: the mean absolute correlation between two random knockout profiles is 0.17 in yeast, 0.09 in K562, 0.20 in RPE1 and 0.16 in the worm, and falls to 0.08, 0.02, 0.03 and 0.08 once ten axes are removed. Third, the same prediction was made from 150 random training perturbations.

In the yeast deletion compendium [6], the mean per-perturbation correlation was 0.113 with no axes removed (positive for 67% of deletions), 0.056 with three removed and 0.041 with ten removed (positive for 62%). The random predictor scored 0.000 (Fig. 1e). The human CRISPRi screens [7] gave almost the same values: 0.113, 0.063 and 0.036 in K562, and 0.095, 0.073 and 0.028 in RPE1. The random predictor scored 0.001 in both. After removing ten axes, more perturbations had a correlation above 0.2 than random predictions did (Fig. 1f): 154 against 29 in yeast, 83 against 0 in K562 and 113 against 4 in RPE1.

Whole-animal RNAi in *C. elegans* gave the same result. In Worm Perturb-Seq [26], about 1,000 metabolic genes were knocked down by feeding RNAi, each in three replicate populations, and whole worms were profiled by RNA-seq. After quality filtering, 957 knockdowns remained, 629 of them with the target measured as a transcript. Reciprocity was 0.087, 0.073 and 0.044 with 0, 3 and 10 axes removed (random −0.009, −0.005 and 0.011), and after ten axes 66 knockdowns exceeded $r = 0.2$ against 26 random predictions (Fig. 1e,f). In every dataset most perturbations lowered their own target, and the number of genes they changed ranged from a median of 4 per yeast deletion to 716 per RPE1 knockdown (Fig. S1).

The strongest cases were functional programmes. In yeast they were ribosome biogenesis (MRT4, NOP12, RSA1, ARX1), Elongator (IKI3, ELP4, ELP6), the RES splicing complex and DNA repair. In K562 they were proteasome subunits, ribosomal proteins and the CCT chaperonin, and in RPE1 HSPA5 and HYOU1, the V-ATPase, DNA replication and ESCRT. In the worm they were respiratory complex I (nduf-5, nuo-2, nuo-6) and cytochrome c (cyc-1), the S-adenosylmethionine synthetases (sams-3, sams-4) and RNA polymerase II subunits (rpb-6, rpb-11).

## Two routes: shared programmes and self-loops

The worked examples in Fig. 1g,h show the two routes. For each, we asked how much of the prediction's covariance with the measurement comes from the gene's own module: the 50 transcripts whose rows are most like its own.

HSPA5 in RPE1 is a self-loop ($r = 0.66$ after removing ten axes). Its closest rows belong to ER chaperones and UPR genes (MANF, HSP90B1, HYOU1, CALR), and its knockdown induces that same group: HSP90B1, HERPUD1, PDIA4 and SDF2L1. The module carries 70% of the prediction. MRT4 in yeast instead works through similar genes ($r = 0.60$). Its closest rows belong to other ribosome-biogenesis factors (ECM1, RRT14, EFM2, ARX1), whose deletions resemble MRT4's, but its own module carries almost none of the prediction.

Other examples fall between: PSMD1 in K562 (21%), and RPS19, TARS and MCM2 (1–5%).

The programme route is concentrated in a small set of pairs. Across all pairs of perturbed genes, row and column similarity barely correlate (Spearman 0.008 in yeast, 0.061 in K562, 0.016 in RPE1). In K562, with no axes removed, the 0.1% of pairs with the most similar rows have a mean column similarity of 0.40, against 0.00 for the less similar half. Among pairs that share no specific GO term, the relation disappears (−0.03 for the top 0.1%). Reciprocity is therefore not a diffuse symmetry of the perturbation matrix: it is carried by members of the same functional programme.

## How large it is

In K562, the essential genes were profiled twice: once in the essential-gene screen and again in the genome-wide screen [7]. For 1,791 targets, the gene-specific profile in one screen gives a replicate ceiling for the other (Fig. 2a). The replicate means were 0.317, 0.238 and 0.174 with 0, 3 and 10 axes removed. Taking the share as (reciprocity − random) / (replicate − random), reciprocity reached 38%, 27% and 20% of the replicate. Miller et al. call for this kind of positive control when calibrating perturbation metrics [14].

The worm screen gives a ceiling within one screen, because each knockdown was profiled in three replicate populations. We scored every predictor against a single replicate, so that all face the same measurement noise. The mean of the knockdown's other replicates reached 0.406, 0.332 and 0.236 with 0, 3 and 10 axes removed, and reciprocity reached 18%, 19% and 11% of it (Fig. 2d). The replicates of a knockdown were sequenced in the same library and share its control baseline, which inflates their agreement, so these shares are lower bounds.

Targets that reproduce well also tend to be predicted well (Spearman 0.37; Fig. 2b). On the 352 targets whose profile still reproduces after ten axes (replicate $r > 0.3$), the share falls to 8%. Reciprocity captures the programme-level part of a knockdown, not its finer target-specific detail.

The programmes are recognisable in the Gene Ontology [27] (Fig. 2c). A perturbed gene's module shares a specific GO term with it (5–200 genes; expression-inferred annotations excluded) more often than random genes do: 2.1-fold in yeast, 3.0- and 3.1-fold in K562 and RPE1, and 2.0-fold in the worm. Reciprocity rises with that coherence. After ten axes are removed, the lowest third by coherence scores 0.017 in yeast, 0.005 in K562, 0.000 in RPE1 and 0.016 in the worm, and the highest third scores 0.065, 0.083, 0.067 and 0.068.

Reciprocity is not confined to perturbations with large effects (Fig. S2a). Binned into fifths by the number of genes they change beyond noise, perturbations show reciprocity in every bin after ten axes are removed, including yeast deletions that change at most one transcript (0.029; random −0.001). Only in K562 does it rise with effect size (0.003 in the weakest fifth, 0.066 in the strongest). How strongly a CRISPRi guide lowers its target makes no difference (Spearman −0.04 in K562, −0.03 in RPE1).

Reciprocity has a limit, however. We trained the predictor on every knockdown of the K562 essential-gene screen and predicted the 4,967 genes that screen measured but did not perturb, scoring against their knockdowns in the genome-wide screen (Fig. S2b). The prediction failed: 0.003 after ten axes (random 0.000), and no better for knockdowns that change hundreds of genes. Essential genes held out of training and scored against the same genome-wide screen were predicted (0.023; random 0.001), so the failure is not a difference between screens. It is also not only that the training set lacks similar genes: at equal similarity to the training rows, the never-perturbed genes still score far lower. A gene's row predicts its own knockdown when losing the gene disrupts the programme it belongs to, as it does for essential genes; membership of the programme alone is not enough. The best-predicted never-perturbed genes were ER and mitochondrial (SEL1L, CALR, PDIA6, mitochondrial ribosomal proteins).

The test needs knockdowns that are strong and reproducible. In the LINCS L1000 shRNA screen [28] (6,318 knockdowns of landmark genes in eight cell lines, 978 measured genes), reciprocity was significant but small: 0.012 with no axes removed and 0.005 with ten (random about zero; Wilcoxon $p = 4 \times 10^{-4}$ and $7 \times 10^{-7}$). The reagents themselves agreed little: a gene's other hairpins predicted one hairpin's profile at 0.076 with no axes removed and 0.061 with ten, and reciprocity reached 10% and 5% of that ceiling. A single hairpin changed a median of 13 of the 978 genes beyond $|z| > 3$, against 7 for empty-vector controls, although the target itself fell (median −3.1 SD). Where a gene's hairpins agreed ($r \geq 0.3$; 598 knockdowns), reciprocity rose to 0.040 (random 0.015) before axis removal. We therefore did not use L1000 as a main dataset.

## The sign depends on the programme

When g is perturbed, its module can go up, as in compensation, or down, as in co-loss. Grouping perturbed genes by programme shows both (Fig. 3a). Modules go up for proteasome subunits; for ER translocation, glycosylation and chaperone genes; for aminoacyl-tRNA synthetases, together with SLC7A5 and EIF3/EIF2 in the amino-acid starvation response; and, at the protein level, for yeast amino-acid biosynthesis genes (ARG7, LEU4, LYS20, ARO8, all Gcn4 targets). They go down for the small ribosomal subunit in both human lines and for the mitochondrial ribosome in K562.

Gene-name groups are a coarse instrument, so we checked them against curated complexes: CORUM for human [29] and the EBI Complex Portal for yeast [30]. For each complex with at least three perturbed and four measured members, we asked whether the rest of the complex moves when one member is perturbed.

The comparison was against the same complex in non-member perturbations of matched strength: for each member perturbation, the 20 non-member perturbations whose profiles have the closest overall SD. This control matters. Members of essential complexes are themselves strong perturbations, and housekeeping complexes fall a little after many strong knockdowns. Overlapping variants of a complex were merged, and entries whose subunits share little function were excluded before testing (Methods).

Four complexes give the clearest results (Fig. 3b–e). The 26S proteasome rises in all four readouts: +1.37 SD beyond matched knockdowns in yeast transcripts, +2.75 in yeast proteins, +2.61 in K562 and +1.24 in RPE1. This is the Rpn4 and NRF1 feedback, seen genome-wide [15,16]. ER-associated degradation (the HRD1 complex) rises in both human lines (+2.02 and +4.18), and so does the oligosaccharyltransferase (+0.73 and +1.52). The 40S ribosomal subunit falls in both human lines (−3.59 and −2.44).

Other complexes depend on context. Respiratory complex I falls in RPE1 (−0.88) but not significantly in K562. Elongator rises in yeast (+1.12) but falls in K562 (−0.49). Chromatin remodellers rise in yeast (ISW2, SWR1, INO80) and INO80 also in both human lines, as do splicing, mRNA export and RNA polymerase II complexes, by smaller amounts (+0.2 to +0.7). At the protein level, yeast mitochondrial enzymes and respiratory complexes fall, while the glycine cleavage system and pyruvate dehydrogenase rise.

The overall balance differs between organisms. Counting independent complexes at FDR $< 5\%$, 14 rise and 5 fall among 69 tested in yeast transcripts, and 3 rise and 10 fall among 39 in yeast proteins. In K562, 36 rise and 7 fall among 410, and in RPE1, 43 rise and 6 fall among 446.

At the transcript level, in both organisms, losing a complex member more often raises the rest of the complex than lowers it. The strongest rises are in protein-quality-control systems. Co-loss is confined to a few programmes: the cytoplasmic ribosome in both human lines, the mitochondrial ribosome, eIF2B and Elongator in K562, and respiratory complex I, ATP synthase and the centrosomal γ-tubulin and augmin complexes in RPE1, the last two probably the population shift described in the next section. In yeast proteins the balance reverses: mitochondrial complexes share the loss at the protein level.

The worm metabolic screen is balanced overall: across 629 knockdowns the module shift averages +0.03 SD, with 159 modules rising by more than 0.5 SD and 146 falling (Fig. 3a). In whole animals, much of the sign follows developmental composition: a knockdown that slows growth lowers yolk and germline transcripts and raises larval cuticle collagens. With those three stage axes projected out (Methods), direction agrees with the uncorrected test only moderately ($r = 0.69$), and one programme survives: fatty-acid synthesis and elongation genes raise their modules (median +0.72 SD, +0.45 after the stage control; pod-2, the acetyl-CoA carboxylase, and the elongases elo-2 and elo-5 by more than 1.6 SD). The apparent rise for respiratory-chain genes (+0.47, −0.09 after the control) and the fall for methionine-cycle genes (pmt-2 −3.3, −0.1 after the control) are composition effects. The worm has 147 curated complexes in the Complex Portal [30], but only two have three perturbed members in this library, so the complex test was not informative there.

Paralogs are the simplest case of compensation. For each perturbed gene we took its closest measured paralog (Ensembl Compara) outside the perturbed locus and compared its change with its change in strength-matched perturbations of other genes (Fig. S2c). Close paralogs (≥ 60% identity) rose in both human lines (+0.72 SD in K562, +0.52 in RPE1; ACTB to ACTG1, TUBB to TUBB4B, EIF1 to EIF1B) and in yeast proteins (+0.89 SD; 38% by more than 1 SD), but not in yeast transcripts (+0.02), where as many fell as rose. In the worm, close paralogs fell (−1.77 SD), as expected if feeding RNAi also silences a near-identical paralog; the falls in yeast transcripts may similarly reflect microarray cross-hybridisation.

The same split between transcripts and proteins holds for complexes. For 256 pairs of a deletion and a complex containing the deleted gene, profiled in both readouts, the rest of the complex rose in transcripts (+0.29 SD) but not in proteins (−0.01; Wilcoxon $p = 1 \times 10^{-5}$), although the two readouts correlate (Spearman 0.37; Fig. S2d). LSM1-7 rose in transcripts (+1.06) and fell in proteins (−0.72), as expected if unassembled subunits are degraded. The 26S proteasome rose in both, more in protein (+1.37 and +2.75). In yeast, compensation by transcription is mostly absorbed before it reaches protein, except for the proteasome, and compensation by paralogs is visible mainly as protein.

The sign is not conserved across species in general. For one-to-one orthologs perturbed in two organisms (83 to 116 per pair, 26 between yeast and worm), module shifts were uncorrelated (Spearman −0.06 to +0.08; Fig. S2e), and the proteasome was the main programme that agreed. Between the two human lines, on the same genes, the sign agreed better (Spearman 0.30; 72% the same sign among strong shifts). Where the lines differ, the pattern is coherent (Fig. S2f). Ribosome-biogenesis genes (UTP20, TSR1, DKC1, WDR12) and centrosomal genes (TUBG1, HAUS subunits, PLK4) lowered their modules only in RPE1; cytoplasmic ribosomal proteins (RPS19, RPS27, RPL5, RPL11) and MYC lowered theirs only in K562. RPE1 knockdowns induced p53 targets far more than K562 knockdowns (mean score 0.40 against 0.03), and the more a knockdown induced them, the more its RPE1 module fell relative to K562 (Spearman −0.26). This fits nucleolar stress signalling to p53 in RPE1, which has intact p53, but not in K562, which lacks it.

## Not a cell-cycle effect, and visible across laboratories

A knockdown that arrests the cell cycle shifts every phase-specific transcript. That could make replication genes appear to "co-lose" their own programme. We projected G1/S, G2/M and proliferation axes, built from the Tirosh et al. phase genes [31], out of every profile (Fig. S3a,b).

Reciprocity changed little: from 0.113 to 0.096 in K562 (positive for 64% of knockdowns; random −0.006) and from 0.095 to 0.088 in RPE1 (random −0.002). The direction scores agreed with the uncorrected ones ($r = 0.80$ in K562 and 0.52 in RPE1). The one pattern that disappeared was the apparent co-loss of replication and centrosome genes in RPE1 (MCM, POLD, HAUS). RPE1 is p53-proficient, and that pattern was a population shift. The proteasome, UPR, synthetase and ribosome results remained.

Finally, we repeated the test on a second readout: the yeast deletion proteomes of Messner et al. [32], about 1,850 proteins measured by mass spectrometry in 4,699 strains (4,550 deletions after averaging replicate strains; Fig. S3c). Protein rows predicted protein columns (mean r 0.041 with no axes removed and 0.016 with ten; random 0.003; Wilcoxon $p = 8 \times 10^{-6}$). Kemmeren transcript rows also predicted Messner protein columns, for 4,324 deletions (0.047 and 0.011; random 0.000; $p = 7 \times 10^{-19}$).

The Kemmeren columns of the held-out deletions were excluded when computing row similarity, so the held-out deletion's own transcript response never entered the prediction. The row comes from microarrays in one laboratory and the column from mass spectrometry in another, so no shared noise, batch or normalisation can make them agree.

The protein signal is weaker than the transcript signal. Proteome buffering, a panel limited to abundant proteins and the lack of a replicate ceiling for these data all fit that.

## Where prediction skill comes from

If responses are carried by programmes, a benchmark's score should depend on how many of its targets sit in coherent programmes. We tested this on the two human screens, both yeast readouts and the worm screen, with the same ten folds, locus masking and gene-specific residual as the reciprocity test (Fig. 4).

Six predictors were compared. Two learn only from the expression data: the linear baseline of Ahlmann-Eltze et al. [12], with the gene embedding taken from the top ten principal components of the training matrix, and the reciprocity predictor itself. Two use only prior knowledge about the target. One is ridge regression from a 64-dimensional embedding of the target's GO annotations [27] to the profile. The other is ridge regression from a second knowledge source: co-essentiality across 1,178 DepMap cancer lines in human cells [33,34], and the genome-wide genetic-interaction profiles of Costanzo et al. in yeast [35]. The last two are a two-layer neural network on both knowledge embeddings, with and without the target's expression row added.

Each held-out perturbation was scored by the correlation of predicted and measured residual, and targets were split into tertiles of GO coherence fixed before scoring.

Expression-trained predictors get their skill from programmes. The linear baseline reached mean $r = 0.128$ in K562 and 0.104 in RPE1. Across GO-coherence tertiles this ran from 0.047 to 0.239 in K562 and from 0.014 to 0.238 in RPE1, a five- to seventeen-fold range. Its predictions lie in the ten shared axes by construction, so with those removed it scores zero. The reciprocity predictor keeps some skill after that step, but almost all of it is in the top tertile (K562 0.005, 0.023, 0.083;

RPE1 0.000, 0.019, 0.067). For these predictors, the share of coherent targets in a test set largely sets the score.

Prior knowledge of the target predicts the profile, and more evenly. GO ridge reached $r = 0.288$ (K562) and 0.310 (RPE1), and the knowledge MLP reached 0.314 and 0.371. With ten axes removed, the knowledge MLP reached 0.120 and 0.142: 69% of the K562 replicate ceiling, against 20% for reciprocity and 0% for the linear baseline (model mean over the replicate mean). In RPE1 its skill barely changed across coherence tertiles (0.143, 0.137, 0.152 with ten axes removed). Shuffling the GO and DepMap features across targets removed all of it (mean $r$ −0.022 to +0.002). No GO annotation in the file used cites the screens themselves.

The row adds nothing to knowledge, and depth adds little to a linear map. Adding the target's expression row to the knowledge MLP did not help (K562 0.300 against 0.314; RPE1 0.354 against 0.371). The network gained little over ridge regression on GO alone (with ten axes removed, 0.120 against 0.116 in K562, 0.142 against 0.131 in RPE1). The information that a gene's row carries about its column is mostly which programme the gene is in, and curated annotation states that more cleanly than a noisy row. Within the top programme-membership tertile the knowledge models exceeded the K562 replicate screen (108% with no axes removed). The replicate is a different screen on a different day, and a smooth, programme-level prediction can match the held-out screen better than a second noisy measurement does. Replicate-scaled scores are therefore not bounded at 100%.

Yeast shows the same order. On the Kemmeren deletions, the expression-trained predictors scored lowest (linear 0.059, reciprocity 0.113, no axes removed). GO ridge reached 0.211 and the knowledge MLP 0.284. With ten axes removed, the linear baseline again scored zero, reciprocity reached 0.041, GO ridge 0.148 and the knowledge MLP 0.168. Adding the row again did not help (0.152). Shuffling the features removed the knowledge models' skill ($|r| \leq 0.010$).

Yeast is the best-annotated eukaryote. Its stratification was shallower than in human cells: reciprocity ran from 0.017 to 0.065 across coherence tertiles with ten axes removed, and the knowledge models were nearly flat. On the deletion proteomes all scores were low. With ten axes removed GO ridge reached 0.042, reciprocity 0.016 and the linear baseline zero. The neural network did not beat ridge, and these models had only about 1,000 training targets.

The worm repeats the pattern with GO as its only knowledge source, since no genome-wide co-essentiality or genetic-interaction map exists for it. With no axes removed, GO ridge reached 0.210, against 0.101 for the linear baseline and 0.087 for reciprocity; with ten removed, 0.099 against zero and 0.044. The knowledge MLP (0.158 and 0.077) did not beat ridge on GO alone, and shuffling the GO features removed the knowledge models' skill ($|r| \leq 0.008$).

## Drugs do not show it, but their targets often rise

A drug that inhibits a protein also perturbs one gene, so we asked whether reciprocity extends to drugs. We used four screens: LINCS L1000 [28], with compounds and shRNA knockdowns in the same eight cell lines (978 genes); sci-Plex [36], 188 compounds in three lines; Tahoe-100M [37], 379 compounds in six of its 50 lines; and the HCT116 proteomes of Mitchell et al. [38], 875 compounds and 7,820 proteins.

Targets came from the Drug Repurposing Hub [39] or the screens' own annotations. A held-out drug's profile was predicted from the drugs whose targets have the most similar rows. Drugs sharing a target with it were excluded from training.

Reciprocity did not carry over (Fig. S4a). In LINCS, drugs did not show it (0.048 with no axes removed and 0.001 with ten; random −0.012 and −0.003), though in L1000 even knockdowns showed little (0.011 and 0.005 for the 7,886 consensus knockdowns at all time points in these lines; random about zero). The same held with thousands of genes and with proteins: 0.001 in Tahoe, −0.000 in sci-Plex and 0.003 in the proteomes after ten axes. Without axis removal, part of the raw signal was matched by the random predictor.

Drugs often do not act mainly through their annotated target (Fig. S4b). Ranked among all knockdowns by similarity to the drug, the target's own knockdown fell in the top 5% for 9% of LINCS drug–target pairs (26,929 pairs; 5% expected) and for 4% of sci-Plex compounds in K562 against Replogle's knockdowns (347 pairs). The clear matches were expected ones: mTOR inhibitors with MTOR knockdown and nucleoside analogues with RRM1 and RRM2.

What drugs share is their class. Two drugs with the same target had more alike profiles than other pairs (Fig. S4c). In transcripts the excess lay mostly on the shared axes: in sci-Plex it fell from 0.16 to zero after ten axes, in Tahoe from 0.045 to 0.015. In proteins more of it remained (0.131 to 0.034). The target leaves a mark on the profile, clearer in proteins, but the target's row does not predict it. This fits the limit found above: a row predicts a perturbation only when that perturbation disrupts the gene's programme (Fig. S2b).

Direction did carry over, in one form (Fig. S4d,e). When a drug changed its target's own transcript by more than 2 SD, the change was more often a rise in the two single-cell screens (Tahoe 6.0% of active drug–target pairs against 1.8%; sci-Plex 5.7% against 3.3%), though not in LINCS or the proteomes (4.9% against 8.2%; 7.4% against 8.1%). The rises recur by drug class and across cell lines, and most are known feedback through the target's own programme. Selinexor raised XPO1 (+9.8 SD, in all six Tahoe lines), HSP90 inhibitors raised HSP90AA1 (+7.4 in sci-Plex) and auranofin raised TXNRD1 (+5.6), the NRF2 response. Smaller rises followed cardiac glycosides (ATP1A1), HDAC inhibitors (HDAC3), proteasome inhibitors (proteasome subunits [16]) and statins (HMGCR, through SREBP2 [20]).

In proteins, antifolates raised DHFR (+11.5), and HSP90 and thioredoxin-reductase inhibitors raised their targets (+2.6 and +3.1). Kinase inhibitors more often lowered their target protein. Selinexor lowered XPO1 protein (−0.6; −1.9 against other compounds) while its transcript rose, so here the cell answers the loss of the protein at the transcript. Among the classes, only topoisomerase II poisons lowered their target transcript (TOP2A, −3.1 in Tahoe). Blocking a protein's activity, unlike removing its transcript, often triggers compensation on that same gene: the self-loop route seen from the drug side.

# Discussion

A gene's response to the rest of the cell predicts what its own loss will do. This holds in yeast, human cells and whole worms, for deletions, CRISPRi and RNAi, and from transcripts to proteins. The effect is modest on average and concentrated in functional programmes. It arises in two ways: genes in one programme respond alike and act alike when lost, and some programmes sense the loss of a member and respond.

The sign of that response differs by programme. Protein-quality-control systems compensate: the proteasome, ER-associated degradation and ER glycosylation. Smaller rises are common across nuclear complexes. Co-loss is confined to the ribosome and some mitochondrial and centrosomal complexes in human transcripts, and to mitochondrial complexes in yeast proteins.

The individual loops are textbook [15–20], and several were named in the human atlas used here [7]. A nematode Perturb-seq study found that knockdown similarity tracks co-expression across 103 nuclear receptors [26]. That is a pairwise version of the programme route in one gene family. The linear baseline of Ahlmann-Eltze et al. already predicts through the target gene's own row of a low-dimensional embedding [12]. In that sense it uses reciprocity without naming it.

Reciprocity is a property of genetic perturbations. In four drug screens, transcriptomic and proteomic, a target's row did not predict the drug's profile. Drugs differ from gene loss in three ways: their profiles are dominated by what a drug class shares, their annotated target often does not drive the profile, and inhibiting a protein leaves its transcript in place. What does carry over is feedback. When a drug blocks a protein whose programme senses it, such as the proteasome, HSP90, XPO1, HMGCR or DHFR, the cell raises that gene. Whether the knockdown sign map predicts which drug targets rebound can be tested directly (Fig. S4e).

Earlier work that infers function from deletion profiles compares columns with columns, not a gene's row with its own column [11,40]. Recent analyses of the same human atlases model regulators and the programmes they control [41], or the total transcriptome-wide effect of each perturbation [42], without testing row against column. Network inference has a theoretical link to reciprocity [43,44]. At a linear steady state, the global response matrix is the negative inverse of the interaction matrix, so symmetric interactions would make rows and columns agree. Our data argue against a literal version of it: between pairs of perturbed genes, direct effects run one way. Pairs in which each gene strongly moves the other were no more common than chance in yeast and RPE1 (93 against 94 expected, 461 against 506), and the worm and K562 had only 1.4 and 2.4 times the chance number (48 against 35; 766 against 314). The strongest sources were ribosome-biogenesis and splicing genes, and the strongest targets were transcripts that respond to almost any perturbation, such as ribosomal proteins, PTMA and histones. Reciprocity is a relation between a gene and its programme, not mutual regulation between gene pairs.

What is new here is the rule stated and measured genome-wide, with locus masking, shared-axis removal, a random predictor and a replicate ceiling. So are its persistence from yeast deletions to human knockdowns and from transcripts to proteins, the split into shared programmes and self-loops, and sign maps against curated complexes with strength-matched controls. Finally, a benchmark across the three species shows that expression-trained predictors score mostly inside coherent programmes, and that knowledge of the target makes the target's own row redundant.

The benchmark confirms where expression-trained baselines succeed and fail: inside coherent programmes, and barely elsewhere (Fig. 4). Annotation-based predictors spread their skill more evenly, so a single average over a target set mixes two quite different abilities.

That simple models on prior knowledge of the target do well is not itself new. Random forests on GO or text embeddings beat fine-tuned scGPT and scFoundation on the Replogle screens [45]. Ridge regression on text embeddings of the target outperformed deep models across eight screens [46], and language-model gene embeddings improve on GO-based deep models [47]. A knowledge-graph model approaches split-half reproducibility for unseen single perturbations [48]. Ahlmann-Eltze et al. tried a GO-derived perturbation embedding in their linear baseline, which did not consistently beat the embedding learned from the data [12]. Per-target agreement between knowledge sources and responses predicts which targets prior-informed models get right [49], and Systema noted partial recovery for functionally coherent gene groups [13].

The present analysis adds five things. It shows where expression-trained baselines get their skill: the linear baseline and the target's own row score almost only on coherent programmes. It adds a shuffled-feature control. It shows that the target's own expression row adds nothing once its annotation is known. Its knowledge models exceed, rather than approach, a replicate screen. And the same order holds in yeast deletions and, more weakly, in deletion proteomes; as far as we know, neither has been used in a perturbation-prediction benchmark.

Cross-context prediction is a different axis. The 2026 Virtual Cell Challenge asked teams to predict 300 CRISPRi knockdowns in cell lines with no perturbation data [5]. All three winning entries carried the measured response to the same knockdown over from other cell lines: a column moved across contexts, not a row turned into a column.

The best entry covered 44% of the distance from the cell-context mean to a replicate, averaged over six metrics. The top models largely reproduced the part of a response shared across lines: the cross-line similarity of their predictions was 0.77–0.89, against 0.55 in the measurements. They missed the line-specific part. That fits the finding here that perturbation responses are carried mostly by programmes.

Reciprocity cannot be used in a line with no perturbations, because rows need perturbations in that line. It applies where a context has been partly perturbed, as in the Challenge's 2025 edition. The replicate-scaled score the Challenge uses is the same calibration as our replicate ceiling (Fig. 2a).

Expression in unperturbed cells is not enough. Co-expression between genes in unperturbed K562 cells does not predict perturbation effects [50]. The row used here is different: it is a response across perturbations, and it is what carries the signal.

The human compensation is not transcriptional adaptation. Mutant transcripts can induce related genes through mutant-mRNA decay [51–53]. CRISPRi silences transcription and produces no mutant mRNA, so the human compensation reported here, including the rise of close paralogs, cannot come from that mechanism.

Several explanations remain open for why the ribosome and respiratory complexes are co-lost in human cells: coordinated transcriptional control of complex subunits, feedback from failed assembly, and selection within the population over the days between transduction and sequencing, which pseudobulk profiles cannot distinguish from regulation. Our cell-cycle control removes one form of selection but not others. Single-cell analyses of the same screens could separate them.

This study has limitations. The average effect is small, and most of the predictive signal comes from a minority of perturbations in coherent programmes. Module and complex direction scores are on transcripts, except for the yeast proteome. CORUM contains many overlapping and some poorly characterised complexes; we merged overlapping variants and excluded functionally incoherent entries, but the human counts should still be read as an order of magnitude. The yeast proteome covers only abundant proteins, and replicate ceilings exist only for K562 and the worm, whose within-library replicates overstate reproducibility. The worm screen covers metabolic genes, not a random sample of the genome: its direction classes are small, and too few curated complexes have three perturbed members for the complex test, and its whole-animal profiles carry developmental composition, which we removed with stage axes defined by gene families. Reciprocity did not extend to genes outside the perturbed set: trained on essential genes, it did not predict knockdowns of non-essential ones. Nor was it useful in the LINCS shRNA screen, whose 978-gene readout and poorly reproducible hairpins leave little to predict. The benchmark's neural network is a small model trained here, not GEARS, scGPT or State [8–10], whose published predictions for these folds do not exist. Annotation-based skill also means that an "unseen" perturbation is often a gene whose programme is already well described.

These results have three implications for virtual cells. First, benchmarks should report skill by programme and against a knowledge baseline. Expression-trained baselines, reciprocity included, score mostly on targets in coherent programmes, so their average tracks the composition of the test set (Fig. 4). Ridge regression from GO annotation, with no expression data about the target, reached two-thirds of the replicate ceiling after shared axes were removed. A neural network on the same features added little, and the target's own row added nothing. Benchmarks for perturbation models [4,12–14] could report skill by coherence tertile and against an annotation baseline. A model that learns something beyond programme membership would then show it outside the coherent tertile, where the simple predictors are weakest.

Second, reciprocity is a consistency check that needs no new experiments. A virtual cell predicts both a gene's response to other perturbations (its row) and the effect of perturbing it (its column). A model that has learned the cell's programmes should reproduce the reciprocity measured here and its sign map: proteasome subunits that induce the proteasome, ribosomal proteins whose loss lowers the ribosome. A model whose rows and columns disagree has learned a list of responses, not the cell.

Third, the yeast results give module-level constraints for a modular virtual yeast. The virtual yeast blueprint decomposes the cell into function-centred modules and relies on deletion data among its sources [3]. Our results give such modules an empirical rule. Some programmes buffer the loss of a member by induction: the proteasome, Elongator, chromatin remodellers and amino-acid biosynthesis. At the protein level, mitochondrial modules share the loss, and proteomes from another laboratory confirm the rule. Comparing human and yeast shows which of these rules carry across species: the proteasome's does, Elongator's does not.

Reciprocity gives a simple prior for a perturbation not yet made, for genes whose loss disrupts their programme: look at how the gene responds to everything else. For genes whose loss the cell absorbs, as for most non-essential genes, it does not. The sign map gives a short list of programmes in which loss of one member is buffered by induction of the rest, and a longer list in which it is shared.

# Methods

## Data

Yeast transcripts came from the Kemmeren et al. deletion compendium [6]: log2 fold changes against the wild-type reference for 6,112 transcripts in 1,480 deletion strains. The 1,464 deletions whose gene is also measured as a transcript were tested. Gene coordinates came from SGD.

Human CRISPRi data were the Replogle et al. pseudobulk profiles [7], z-normalised against non-targeting control cells. The essential-gene screens in K562 (day 6; 2,057 knockdowns) and RPE1 (day 7; 2,393) were used, and the K562 genome-wide screen (day 8) as a replicate. Readout genes were restricted to the 7,079 measured in all three screens. One guide set was kept per target: the one with the strongest knockdown of its own transcript. Knockdowns whose target is among the readout genes were tested: 1,792 in K562 and 2,065 in RPE1. Gene coordinates came from Ensembl.

Yeast proteins came from the Messner et al. deletion proteomes (non-imputed matrix, Mendeley Data 10.17632/w8jtmnszd9.2) [32]. Each sample was log2-transformed and median-centred, and each plate was centred on the median of its knockout samples. Replicate strains were averaged, each protein was scaled to unit SD, missing values were set to zero, and accessions were mapped to ORFs through UniProt. The result was 1,850 proteins in 4,550 deletions.

Worm data were the metabolic-gene library of Worm Perturb-Seq [26] (read counts after the authors' sample quality control, Zenodo 10.5281/zenodo.15223779): whole-animal feeding RNAi from the first larval stage, three replicate populations per knockdown, 3′ RNA-seq of gravid adults. Clones the authors flagged as vector-like, without signal, short, multi-target or vector-contaminated were dropped, and the remaining clones were mapped to WormBase genes. Counts were converted to log2 CPM, and readout genes were the 6,567 with mean CPM ≥ 10. Within each sequencing library, each sample's profile was taken relative to the mean of that library's empty-vector samples, and each gene was scaled by the SD of vector samples around their library mean. A knockdown's profile is the mean of its replicates. This gave 957 knockdowns, 629 of whose targets are measured; the target's own transcript fell by a median of 7.5 control SDs. Operons and gene coordinates came from WormBase WS283 [54].

As a quality control, each perturbation's effect on its own target was measured as the target's value in its own profile, in units of that profile's SD (Fig. S1a,b). The target transcript fell below −2 SD in 97% of yeast deletions, 93% of K562 and 67% of RPE1 knockdowns, and 88% of worm knockdowns; Replogle et al.'s own estimate puts median remaining expression at 17% (K562) and 9% (RPE1). In the yeast proteome the deleted protein was usually not detected at all (1,061 of 1,140 deletions whose protein is in the panel). The size of each perturbation's effect, as the number of genes changed beyond noise, differs widely between datasets (Fig. S1c): a median of 4 transcripts per yeast deletion (half change 3 or fewer, as Kemmeren et al. reported), against 232 in K562, 716 in RPE1 and 232 in the worm, where 52%, 66% and 81% of perturbations exceed the 95th percentile of control profiles.

## Reciprocity test

Perturbations were held out in 10 folds. For a held-out perturbation g, each measured gene's row was correlated with g's over training columns only. In each training column, the perturbed gene's locus (the gene and every gene within 10 kb in yeast or 50 kb in human) was set to missing, and residuals were taken from the training mean. The prediction for g was the weighted mean of the residual columns of the 150 training perturbations with the most similar rows, with weights $\max(\text{similarity}, 0) + 0.001$. It was scored by Pearson correlation with g's measured residual, excluding g's locus. For $K = 0$, 3 and 10, the top K left singular vectors of the training residual matrix were projected out of both vectors before scoring. As a control, the same score was computed for the mean of 150 random training columns.

Because g's row is compared with other rows over training columns, a training column whose perturbed locus contains g carries g's own knockdown into that comparison. To check this, those columns were also dropped from g's row comparison. This changed mean reciprocity by at most 0.0003 in any dataset and readout, and the number of perturbations with $r > 0.2$ after ten axes were removed by at most two.

For the cross-modality test, rows came from the Kemmeren transcript matrix with the held-out deletions' columns removed. Columns were the proteome profiles.

## Shared axes

The shared axes were the principal components of the residual matrix (profile minus the mean over perturbations, each perturbation's locus masked). Each of the first five was named from a hypergeometric GO enrichment (terms with 10–500 annotated genes) of the 150 genes with the highest and the 150 with the lowest loadings, oriented so that the typical knockout scores positively. How alike unrelated knockouts look was measured as the mean absolute correlation between the residual profiles of 3,000 random pairs of knockouts, with 0, 3 or 10 axes removed.

## Replicate ceiling

For the 1,791 targets with a reciprocity score among the 2,053 present in both K562 screens, each target's gene-specific profile was correlated between the two screens after the same masking and axis removal. The share of the ceiling is (reciprocity − random) / (replicate − random), using means over the same targets.

In the worm, the target of each held-out knockdown was one replicate profile (its first), and the ceiling predictor was the mean of its other replicates; reciprocity and the random predictor were scored against the same single replicate, after the same masking and axis removal.

## Modules, direction and GO coherence

A perturbed gene's module is the 50 genes whose rows, computed over all other perturbations, correlate most with its row; its locus is excluded. The module shift is the mean of the gene's own column over its module minus the mean over random genes, in units of the column's SD.

GO coherence is the fraction of the module that shares a specific GO term with the perturbed gene, compared with 20 random draws of annotated genes. Specific terms have 5–200 annotated genes, and IEP annotations were excluded. The share of the prediction carried by the module is the module genes' share of the covariance between prediction and measurement.

## Pairwise similarity

For every pair of perturbed and measured genes, row similarity was the correlation of their rows over perturbations other than the perturbed genes, and column similarity was the correlation of their columns over genes outside every perturbed locus, after removing 0 or 10 shared axes. The two were compared by Spearman correlation and by row-similarity percentile. The same comparison was repeated for pairs sharing no specific GO term.

## Curated complexes

Complexes came from CORUM for human [29] and from the Complex Portal for *S. cerevisiae* S288C and *C. elegans* [30], with UniProt accessions mapped to ORFs (yeast) or to gene names (worm, reviewed UniProt entries). CORUM subunit synonyms were used to match the older gene symbols of the screens, except where a synonym is the current symbol of another gene. CORUM also includes single-study pulldowns of abundant, functionally unrelated proteins, such as actin, GAPDH, tubulin and vimentin. Before any testing, a complex was therefore kept only if at least half of its annotated subunit pairs share a specific GO term (5–200 genes; IEP-only and NOT annotations excluded); the same rule was applied to the Complex Portal. A complex was tested if it had at least three perturbed and four measured members.

For each member perturbation, the shift is the mean of the column over the complex's other measured members (the perturbed locus masked, matched on Ensembl identifiers in human) minus the mean over all other genes, in column-SD units. A complex's shift is the mean over its member perturbations. Its usual response is the same quantity over the 20 non-member perturbations closest in profile SD to each member perturbation.

The specific shift is the difference between the two. Its p value came from 2,000 draws of one strength-matched non-member per member perturbation, with Benjamini–Hochberg correction across complexes.

To count independent complexes, significant complexes were kept greedily, strongest first. A complex was dropped if its perturbed members overlapped a kept complex with Jaccard index > 0.3.

## Follow-up analyses

Effect size: perturbations were split into fifths by the number of genes changed beyond noise (Fig. S1c rules) or by CRISPRi knockdown (1 − remaining fraction), and reciprocity and the random predictor were averaged within each fifth. Never-perturbed genes: the reciprocity predictor was trained on all 2,057 K562 essential-screen knockdowns (locus masks as above) and applied to the 4,967 genes measured but not perturbed there whose knockdown is in the genome-wide screen; profiles were scored outside the 50 kb locus after removing 0 or 10 shared axes of the training screen. The positive control used the essential-screen genes, each with its own training column left out, scored on the genome-wide screen.

Paralogs and orthologs came from Ensembl Compara (BioMart, Ensembl release of June 2026). A paralog pair was used if both percent identities were at least 25, and the closest measured paralog outside the perturbed locus was taken. Its column z-score in the perturbation was compared with its mean in the 20 non-paralog perturbations of closest overall SD; p-values came from 2,000 draws of that set. For transcripts against proteins, each (deletion, complex) pair in both yeast readouts was scored as the mean column z of the other measured members minus the column mean. Direction across species used one-to-one orthologs. p53 target scores were the mean of 16 canonical targets (CDKN1A, MDM2, BAX and others; full list in the code) in each knockdown profile. Pairwise effects: for genes perturbed and measured, $e(A \rightarrow B)$ is B's column z in A's perturbation, with locus masks; pairs with $|e| > 3$ in both directions were compared with the number expected if the two directions were independent.

## LINCS shRNA knockdowns

LINCS L1000 level-5 signatures (GSE92742) [28] were taken at 96 h in the nine core cell lines: consensus gene signatures (trt_sh.cgs) as knockdown profiles, individual hairpin signatures (trt_sh) and empty-vector signatures (ctl_vector). Lines with at least 500 consensus signatures were kept (eight; VCaP has 28). Landmark genes and knockdown targets were mapped to Ensembl through the Ensembl BioMart archive, by Entrez identifier, else by symbol. Knockdowns of landmark genes were profiled as their own batch; mixed with other knockdowns, the random predictor scored as high as reciprocity, so only knockdowns of landmark genes were used, as targets and as training columns. The test was otherwise as for Perturb-seq (10 folds, 150 most similar training knockdowns, targets and landmarks within 50 kb masked). For the replicate ceiling, the target was one hairpin's signature and the ceiling predictor the mean of the gene's other hairpins. Effect size was the number of landmarks with $|z| > 3$ in a single hairpin, compared with empty-vector signatures.

## Drug screens

LINCS L1000 level-5 signatures (GSE92742) [28] were used for compounds at 10 µM and 24 h and for shRNA consensus gene signatures, in the eight core cell lines that have both. sci-Plex 3 [36] pseudobulk profiles (log1p CP10k minus the same line's vehicle; 6,941 genes) came from scPerturb [55], at 10 µM. For Tahoe-100M [37], the authors' pseudobulk DESeq2 Wald statistics against DMSO were read at 5 µM in six lines (A549, HT-29, HepG2/C3A, PANC-1, NCI-H460, SK-MEL-2), keeping genes tested in more than 90% of compounds (17,000–24,000 per line). HCT116 proteomes (log2 fold change against DMSO, 24 h, 10 µM) came from Mitchell et al. [38], supplementary table 1, keeping proteins quantified in at least 80% of compounds; missing values were set to zero. Targets were the authors' primary and secondary targets for the proteomes, Tahoe's annotation for Tahoe, and the Drug Repurposing Hub [39] otherwise. A drug was testable if a target was measured; with several targets, the target row was the mean of their rows. Genes were standardised across each line's drug profiles (sci-Plex, Tahoe, proteomes).

LINCS knockdowns of landmark genes were profiled as their own batch, so the knockdown-to-knockdown reference used only those knockdowns, excluded the held-out gene's other time points from training, and the target-knockdown rank was taken within that batch. Drug-to-drug reciprocity followed the main test, with 10 folds over testable drugs. The prediction used the training drugs whose target rows were most similar (20 in sci-Plex, 30 in Tahoe and the proteomes, 50 in LINCS), excluding every drug that shared a target or name with the held-out drug. The target genes were masked from scoring, and $K = 0$, 3 and 10 shared axes were removed. For knockdown rows against drugs, LINCS shRNA rows, or Replogle K562 rows for sci-Plex K562, chose the 150 most similar knockdowns. Same-target similarity was the mean correlation of drug pairs sharing a target, minus that of other pairs, after $K$ axes were removed. The target's own change was its value in the drug profile in units of the profile's SD. Active drugs changed at least 100 genes beyond $|z| > 3$ ($|z| > 2$ in LINCS). For the class panel (Fig. S4e), compounds were matched by name to ten drug classes, and the target's value (SD of the profile, without gene standardisation) was summarised as the median over compounds and lines. To ask whether a drug resembles its target's knockdown (Fig. S4b), each compound's profile and every knockdown profile in the same cells were centred on their screen means and correlated, and the target's knockdown was ranked among all knockdowns: LINCS compounds against LINCS shRNA knockdowns in the same line, and sci-Plex K562 compounds against Replogle's genome-wide K562 CRISPRi screen on shared genes.

## Cell-cycle composition

G1/S and G2/M gene sets [31] and a proliferation axis were orthonormalised and projected out of every profile. Reciprocity and module direction were then recomputed. In the worm, the analogous stage axes were the mean profiles of vitellogenins (vit-1 to -6, yolk), cuticle collagens (col, dpy, rol, sqt and bli genes; molting) and germline genes (pgl, glh, cey, mex, puf, oma, gld, pos-1 and replication histones); they carry 25% of the variance of worm knockdown profiles. With them removed, worm reciprocity is 0.078 (0.087 before; random predictor 0.009).

## Benchmark

Folds, locus masks and the gene-specific residual (profile minus the training mean, locus masked) were those of the reciprocity test. The linear baseline [12] fits $Y \approx G W P^T$, with G the top ten principal components of the training residual matrix (genes × perturbations, scaled by singular value), P the rows of G for the perturbed genes, and ridge $\lambda = 0.1$.

The GO embedding is a gene × term matrix of specific terms (5–500 genes; evidence codes IEP, HTP, HDA, HMP, HGI and HEP excluded), row- and column-normalised and reduced to 64 dimensions by truncated SVD. Replogle gene symbols were mapped to current HGNC symbols through the GAF synonym column. The DepMap embedding is a 64-dimensional truncated SVD of the DepMap 24Q4 Chronos gene-effect matrix [33,34]. In yeast, GO annotations came from SGD and were keyed by ORF, and the second embedding is a 64-dimensional truncated SVD of the symmetrised Costanzo et al. genetic-interaction matrix (SGA NxN, ε scores, 4,458 query and array genes) [35]. Yeast coherence tertiles are those of the Kemmeren transcript modules, used for the proteome too. In the worm, GO annotations came from WormBase (WS289) keyed by public gene name, and there is no second embedding. For the proteome, only deletions whose protein is measured are training targets, as in the reciprocity test.

Ridge models predicted the scores of the held-out profile on the top 100 principal components of the training residuals, with the penalty chosen by leave-one-out error within the training fold. The neural networks have two hidden layers of 256 units (GELU, dropout 0.2, AdamW) and were trained to the same 100 scores, with early stopping on 10% of the training fold. Their row features were the target's expression row projected on the top 50 right singular vectors of the training matrix. As a negative control, the knowledge features were permuted across targets (K562, yeast transcripts and worm).

Scores are per-perturbation Pearson correlations over readout genes outside the locus, with zero or ten shared axes (training principal components) projected out of both prediction and measurement. GO coherence tertiles were computed as in Fig. 2c. Code: `benchmark.py`.

### Statistics and code

Means are shown with bootstrap 95% confidence intervals or standard errors, as stated in each legend. Comparisons with the random predictor use paired Wilcoxon tests. All code is in the code repository, and each analysis writes its results to `results/`.

## Data availability

All data analysed are public. Yeast deletion transcriptomes: Kemmeren et al. [6] (deleteome.holstegelab.nl, file deleteome_all_mutants_ex_wt_var_controls.txt). Human CRISPRi Perturb-seq: Replogle et al. [7] (pseudobulk files on Figshare, 10.25452/figshare.plus.20029387). Yeast deletion proteomes: Messner et al. [32] (Mendeley Data, 10.17632/w8jtmnszd9.2). Worm Perturb-Seq: Zhang et al. [26] (Zenodo, 10.5281/zenodo.15223779; GEO GSE255865), with WormBase WS283 gene and operon annotations and WS289 GO annotations. Complexes: CORUM [29] and the EBI Complex Portal [30]. Gene Ontology annotations: GO Consortium releases for human and SGD for yeast [27]. Co-essentiality: DepMap Chronos 24Q4 [34] (Figshare, 10.25452/figshare.plus.27993248). Yeast genetic interactions: Costanzo et al. [35] (Data File S1). LINCS L1000 shRNA knockdowns and drug screens: LINCS L1000 [28] (GEO GSE92742; gene coordinates from the Ensembl BioMart archive of June 2026); sci-Plex 3 [36] (GEO GSE139944, via scPerturb [55]); Tahoe-100M [37] (Hugging Face, tahoebio/Tahoe-100M, pseudobulk differential expression); HCT116 drug proteomes, Mitchell et al. [38] (supplementary tables; raw data MassIVE MSV000089282); drug targets from the Drug Repurposing Hub [39] (release 2020-03-24). Source URLs and SHA-256 checksums of every downloaded file are listed in the code repository.

## Code availability

All code, per-analysis results and figure scripts are available at https://github.com/perez-kevin/reciprocity.

## Competing interests

The author declares no competing interests.

## Funding

This work received no specific funding.

## Author contributions

K.P. conceived the study, performed the analyses and wrote the manuscript.

## Use of AI tools

Analysis code and text were drafted with the assistance of an AI model (Claude, Anthropic). The author reviewed and verified all code, results and text and takes full responsibility for the content.

# Figures

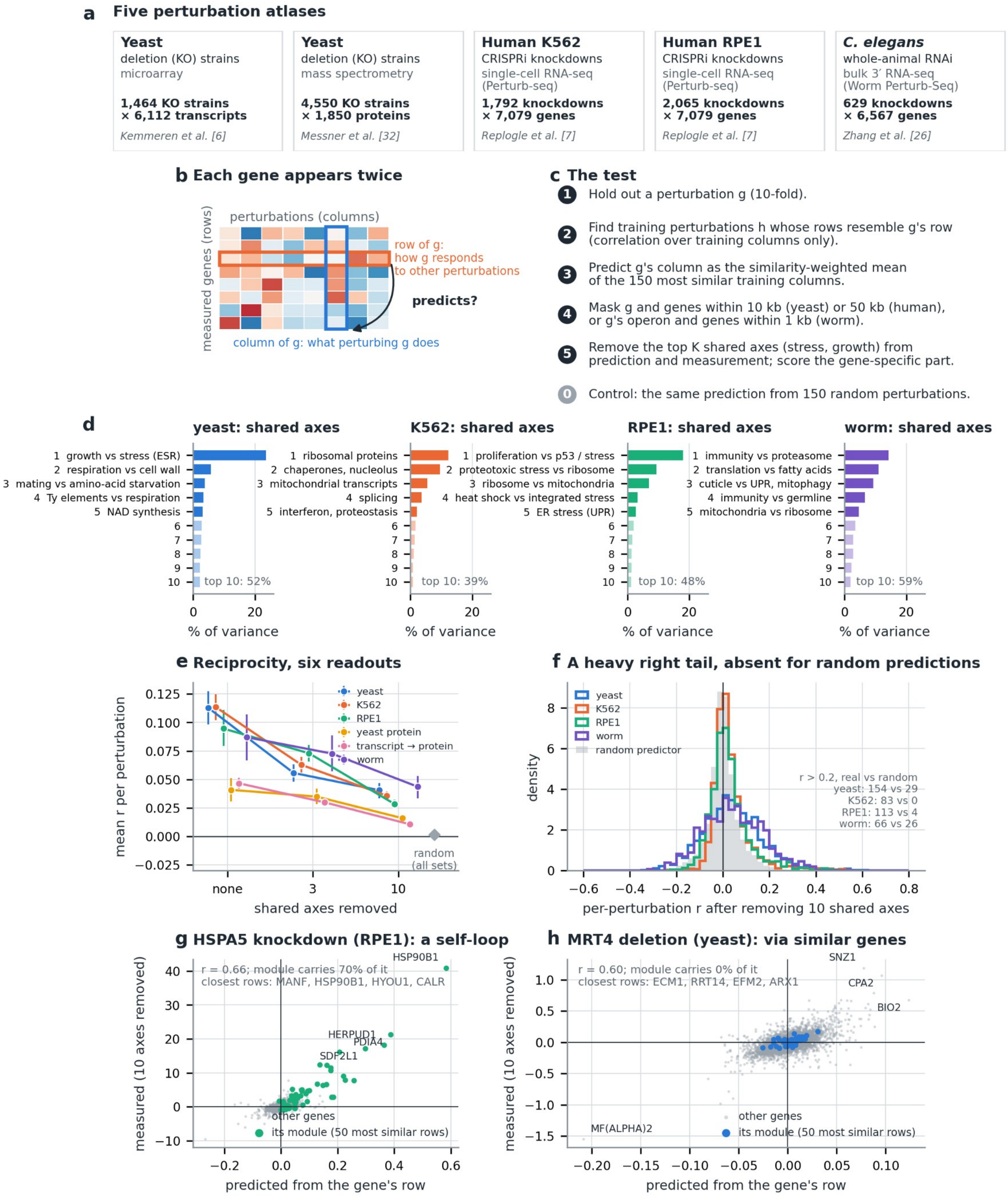

**Figure 1. A gene's row predicts its own perturbation.** **(a)** The five perturbation atlases: organism, perturbation, readout, and the numbers of tested perturbations and measured features. **(b)** In a perturbation matrix, a gene appears as a row (its response to other perturbations) and as a column (the effect of perturbing it). **(c)** The test. **(d)** The ten shared axes removed in each dataset (principal components of the knockout residuals), with their share of the variance. The first five are named from GO enrichment of the 150 genes loading most strongly on each side; where an axis contrasts two programmes, both are given. **(e)** Mean per-

perturbation correlation for six readouts, by number of shared axes removed, with bootstrap 95% intervals. Grey diamond: the random predictor. **(f)** Distribution of per-perturbation correlations after removing ten axes, for real and random predictions. **(g)** HSPA5 knockdown in RPE1, held out: measured against predicted, both after removing ten shared axes. Green points are its module (the 50 genes with the most similar rows), which carries 70% of the prediction: a self-loop. **(h)** MRT4 deletion in yeast, held out. The prediction comes from deletions of genes with similar rows (ribosome-biogenesis factors), not from MRT4's own module.

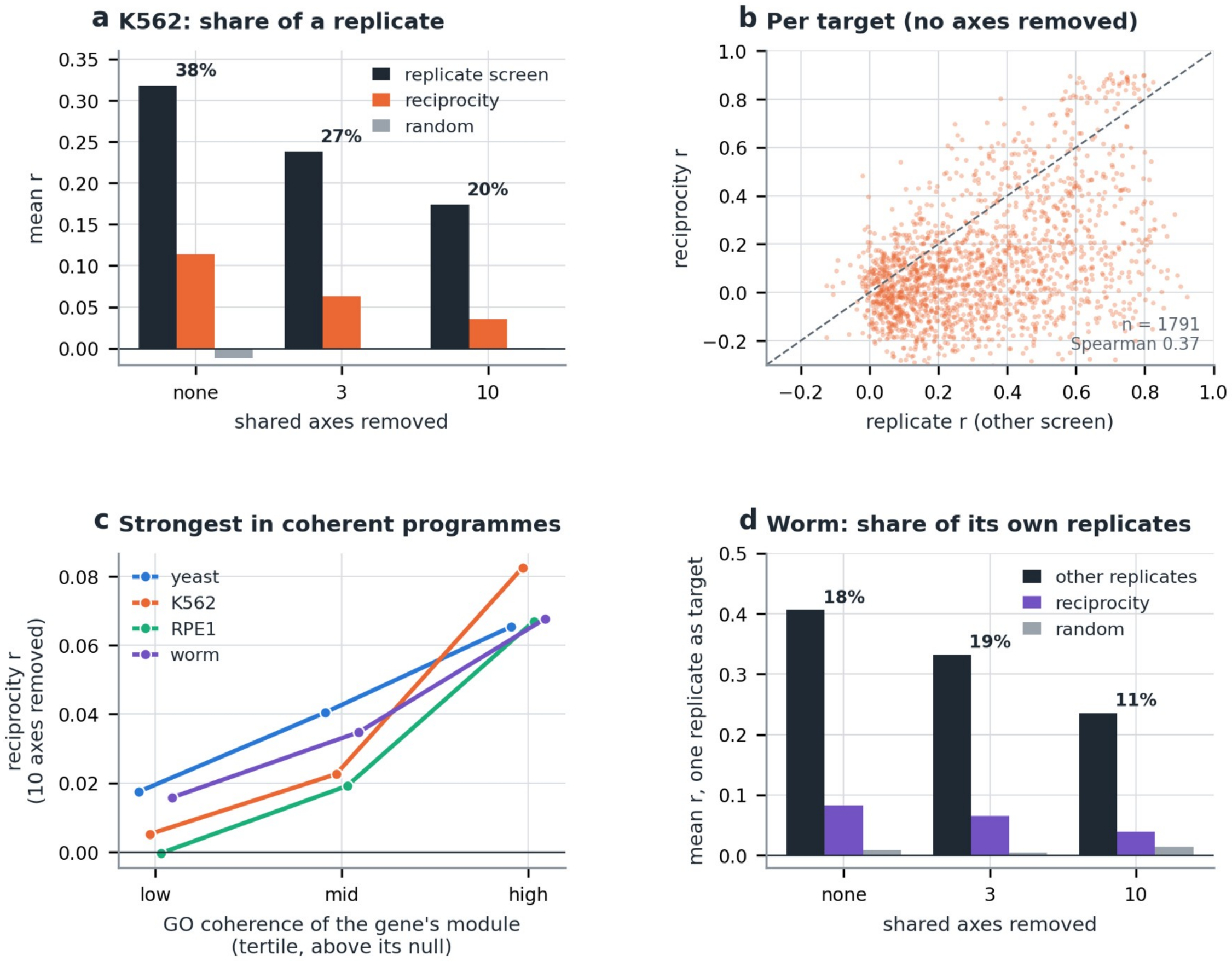

**Figure 2. Size and location.** **(a)** K562: mean correlation of the gene-specific profile with an independent replicate screen, of the reciprocity prediction and of the random predictor, over the same 1,791 targets. The percentage is reciprocity's share of the replicate ceiling. **(b)** Per target, with no axes removed: reciprocity against replicate correlation. **(c)** Reciprocity after removing ten axes, by tertile of the GO coherence of the gene's module (above its own null). **(d)** Worm: each held-out knockdown scored against one of its replicates, for the mean of its other replicates, the reciprocity prediction and the random predictor; percentages are reciprocity's share.

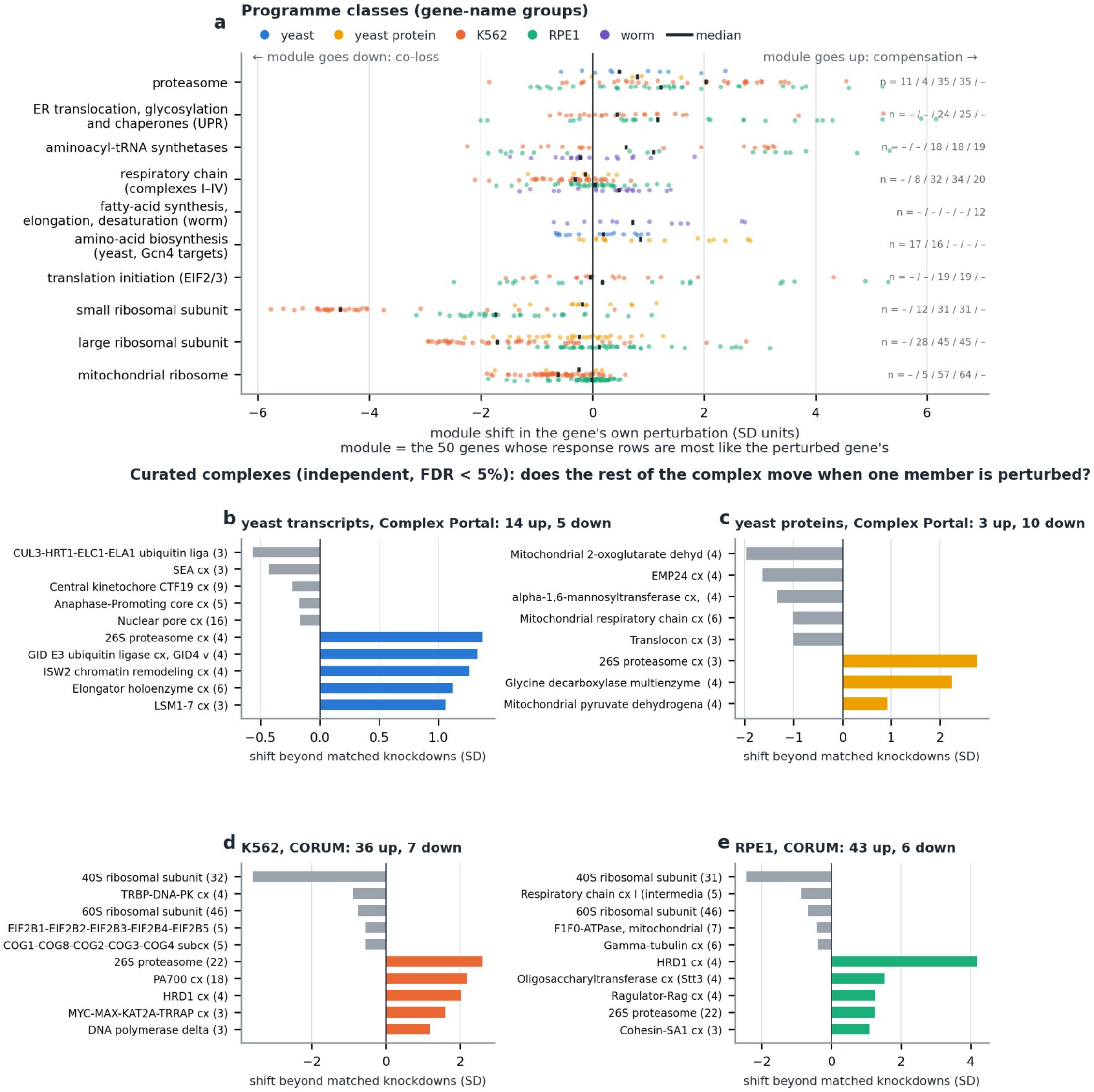

**Figure 3. The sign depends on the programme.** **(a)** Module shift in the gene's own perturbation, for perturbed genes grouped by gene-name class. Black bars are medians; numbers at right are counts for yeast, yeast protein, K562, RPE1 and worm. The fatty-acid class is covered only by the worm metabolic library; the respiratory-chain class also includes human and yeast-protein genes. Worm values are before the developmental-stage control (see text). **(b–e)** Curated complexes: how far the rest of a complex moves in its members' perturbations, beyond strength-matched non-member perturbations. Shown are up to five of the strongest independent complexes in each direction (FDR < 5%), with the number of perturbed members in parentheses; headers give the counts of independent significant complexes. Yeast transcripts (b) and yeast proteins (c) use the Complex Portal; K562 (d) and RPE1 (e) use CORUM.

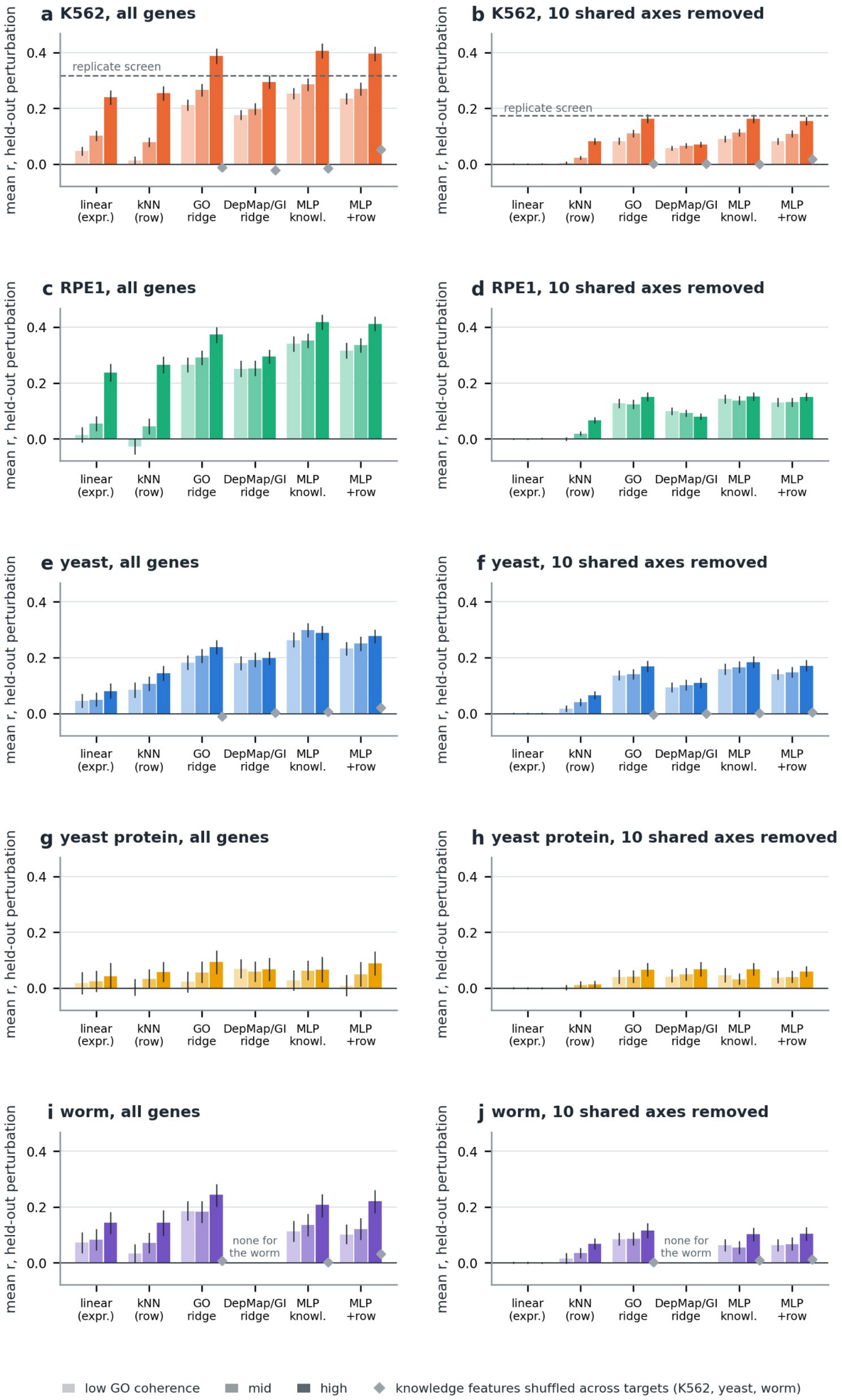

**Figure 4. Where prediction skill comes from.** Mean correlation of predicted and measured gene-specific profiles of held-out knockdowns, by GO-coherence tertile of the target (light to dark), with bootstrap 95% intervals. All panels share one y scale. **(a,b)** K562 with no axes and with ten shared axes removed. The dashed line is the mean correlation between the two K562 screens over all scored targets. It is a reference, not an upper bound: both screens are noisy, while a model trained on many targets predicts a less noisy profile and can correlate better with either screen than the two screens do with each other; grey diamonds (here and in e,f,i,j) are the knowledge models with their features shuffled across targets. **(c,d)** RPE1. **(e,f)** Yeast deletion transcriptomes. **(g,h)** Yeast deletion proteomes, with the coherence tertiles of the transcript modules. **(i,j)** Worm Perturb-Seq, with GO as the only knowledge source. Linear (expr.): the linear baseline of Ahlmann-Eltze et al. kNN (row): reciprocity. GO and DepMap/GI ridge: ridge regression from annotation, or from co-essentiality (human) or genetic-interaction (yeast) embeddings. MLP: a neural network on both embeddings, without (knowl.) and with (+row) the target's expression row.

# Supplementary figures

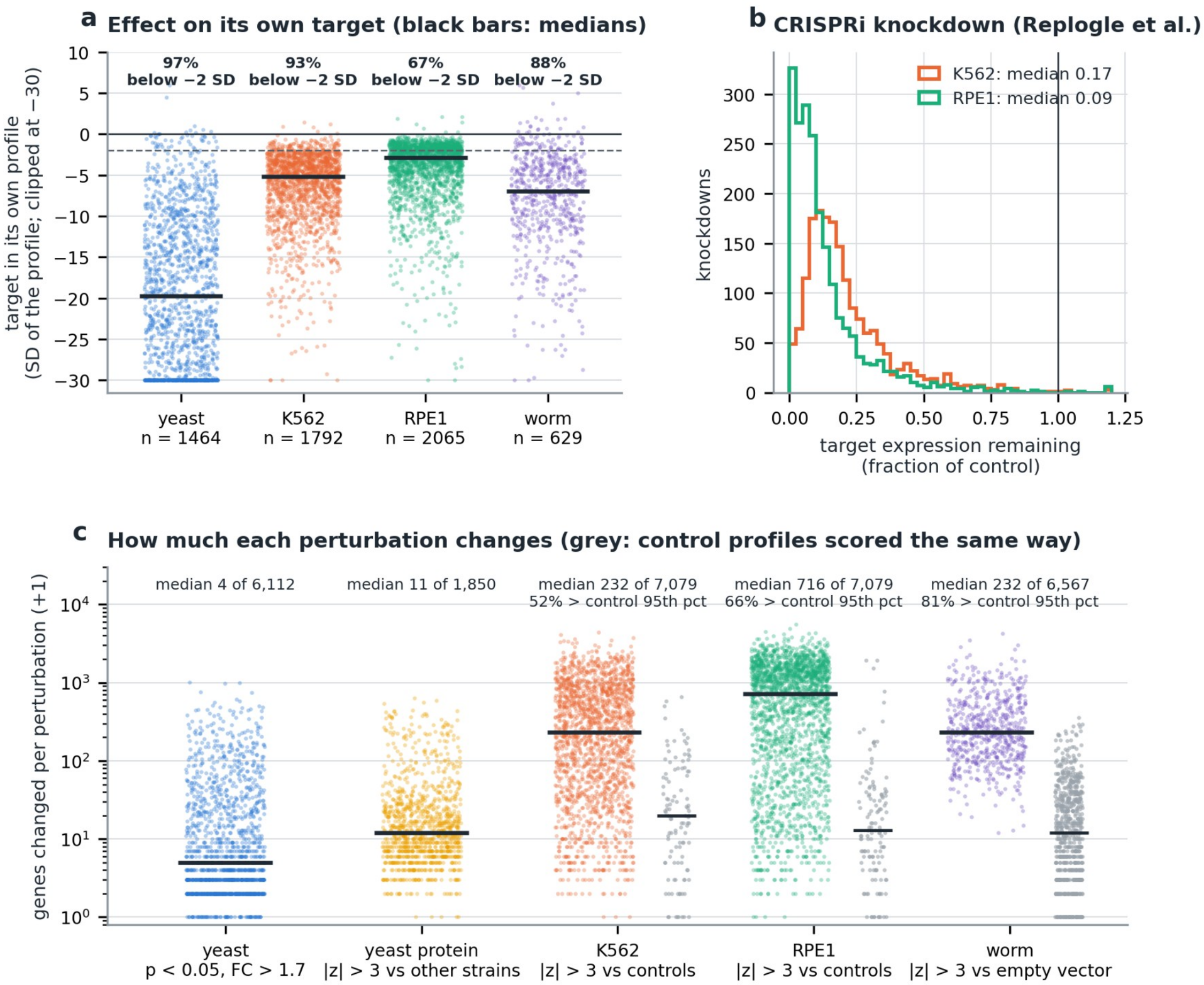

**Figure S1. Quality control: each perturbation's effect on its own target, and how much it changes.** **(a)** The target's value in its own profile, in units of that profile's SD, for every perturbation whose target is measured as a transcript (clipped at −30). Black bars: medians; above each dataset, the share below −2 SD (dashed line). **(b)** Remaining target expression in the CRISPRi screens, as estimated by Replogle et al. RPE1 knockdowns are strong (median 9% remaining) although they score lower in panel a, because RPE1 profiles are more spread out (median profile SD 0.23, against 0.14 in K562). **(c)** Measured genes changed per perturbation (log scale, plus one); black bars, medians. Yeast transcripts: the authors' criterion ($p < 0.05$, fold change > 1.7). K562 and RPE1: $|z| > 3$ against non-targeting controls; grey, each control profile scored the same way. Worm: $|z| > 3$ against empty-vector noise, allowing for replicate number; grey, vector samples scored against their library's other vectors. Yeast proteins: no controls exist, so $|z| > 3$ is measured across deletion strains. Above each dataset: the median and, where controls exist, the share of perturbations above the controls' 95th percentile.

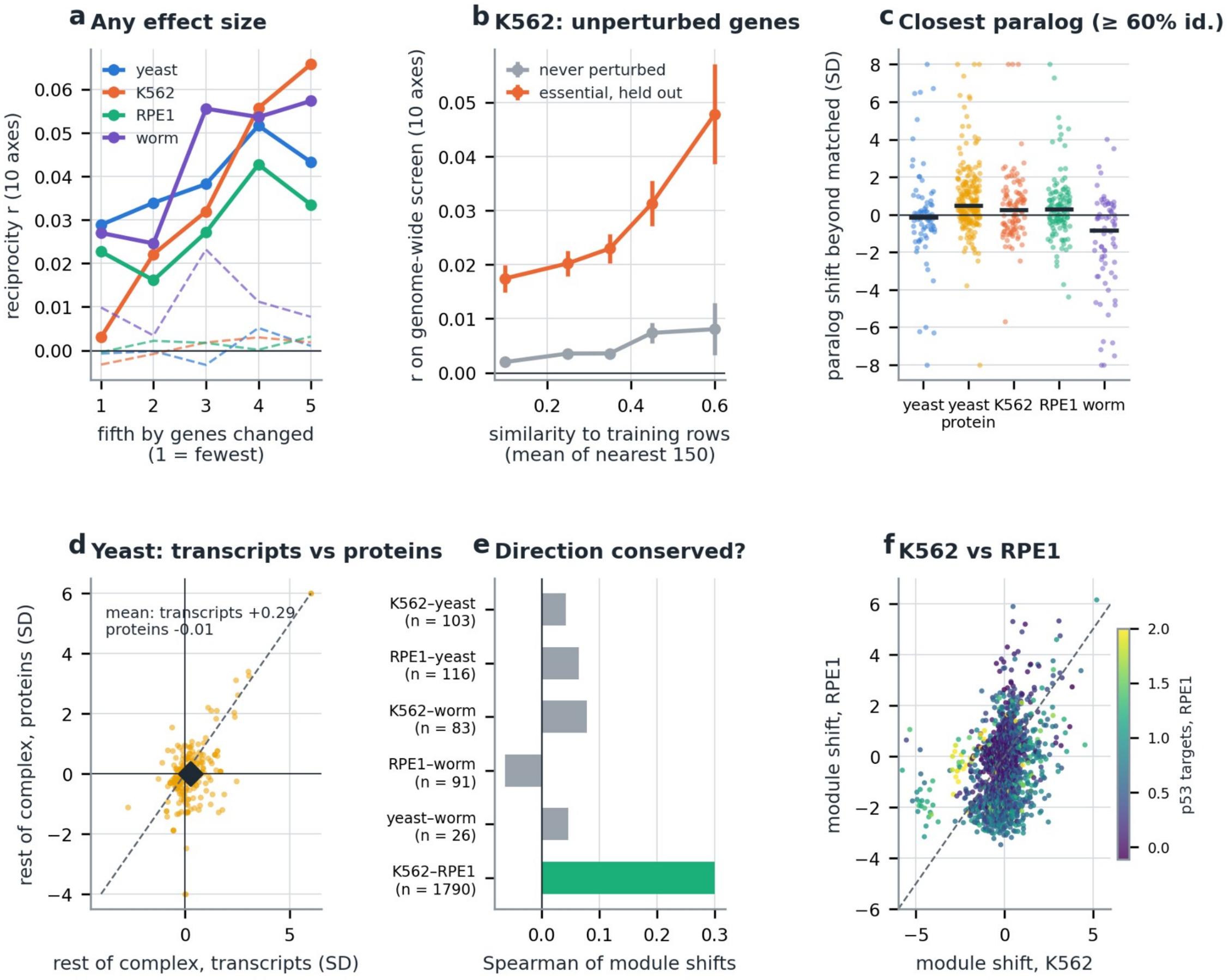

**Figure S2. Limits and extensions.** **(a)** Reciprocity after ten shared axes (solid) and the random predictor (dashed) by fifths of the number of genes each perturbation changes beyond noise (Fig. S1c rules). **(b)** Prediction of knockdowns never made in the training screen: K562 genome-wide knockdowns of genes not perturbed in the essential-gene screen (grey) and essential-screen genes held out of training (orange), both scored on the genome-wide screen after ten axes, by the mean similarity of the 150 nearest training rows; error bars, standard errors. **(c)** Specific shift of the closest paralog (≥ 60% identity) in each perturbation, beyond strength-matched perturbations; black bars, medians. **(d)** The rest of a complex after deleting one member, in yeast transcripts and proteins, for 256 (deletion, complex) pairs. **(e)** Spearman correlation of module shifts between one-to-one orthologs perturbed in two organisms, and between K562 and RPE1 for the same genes. **(f)** Module shift in K562 against RPE1 for the same knockdowns, coloured by p53-target induction in RPE1.

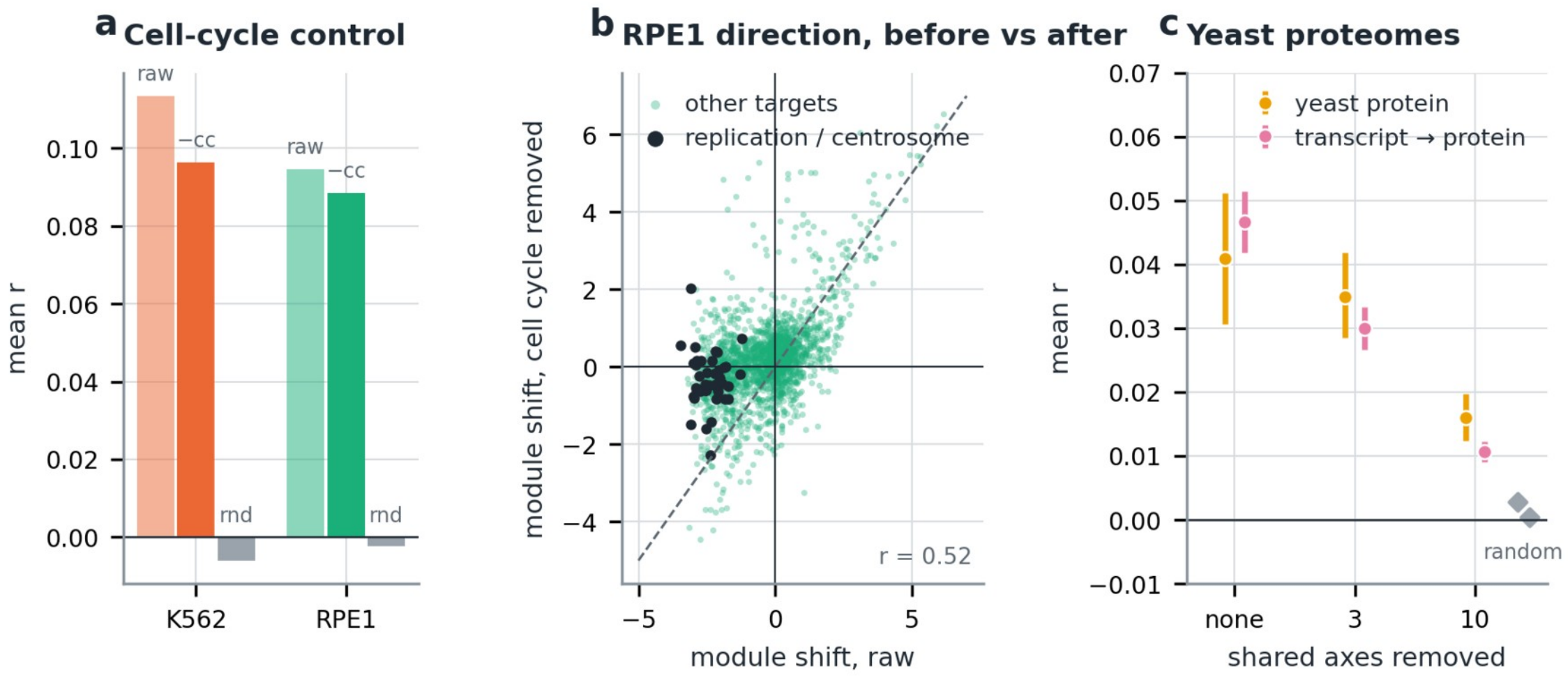

**Figure S3. Controls. (a)** Reciprocity before (light) and after (dark) projecting out cell-cycle axes, with the random predictor. **(b)** RPE1 module shift before and after the cell-cycle control. Dark points are replication and centrosome genes, whose co-loss disappears. **(c)** Yeast deletion proteomes. Protein rows predict protein columns, and Kemmeren transcript rows predict proteome columns from another laboratory and technology. Grey diamonds: random predictor.

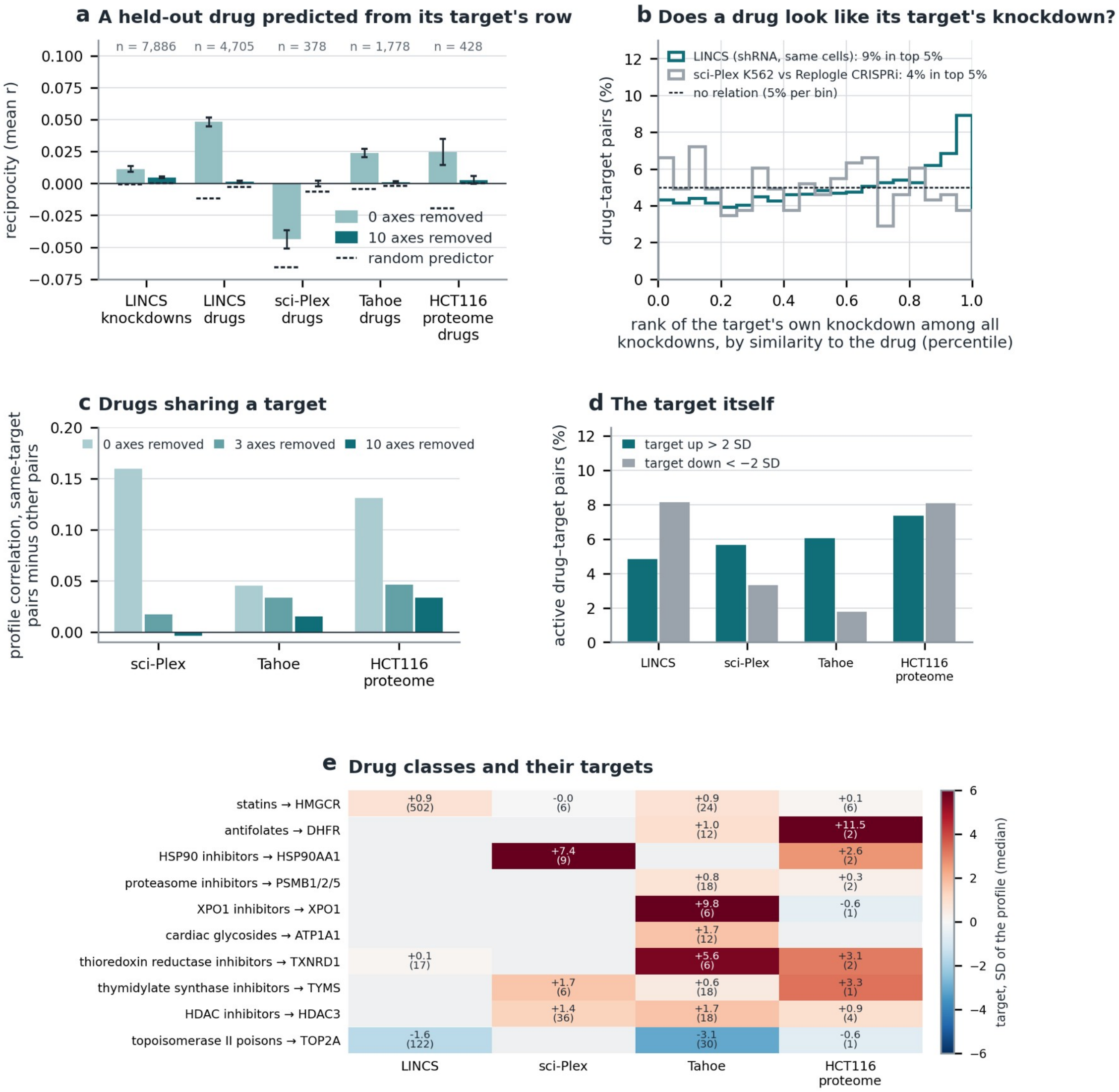

**Figure S4. Drugs.** **(a)** Reciprocity for a held-out drug predicted from the drugs whose target rows are most similar, with no axes (light) and ten axes (dark) removed. Dashed lines: random predictor; error bars: standard errors. LINCS knockdowns are the reference (shRNA to shRNA in the same cell lines). sci-Plex at 10 µM, three lines; Tahoe at 5 µM, six lines; HCT116 proteomes, one line. **(b)** Rank of the target's own knockdown among all knockdowns, by correlation with the drug's profile: LINCS compounds against LINCS shRNAs in the same line, and sci-Plex K562 compounds against Replogle K562 CRISPRi. If drugs acted mainly through their target, the distribution would pile up at the right; the dashed line is no relation. **(c)** Mean profile correlation of drug pairs sharing a target minus that of other pairs, after 0, 3 and 10 shared axes were removed. **(d)** Share of active drug–target pairs in which the target's own transcript (protein, for HCT116) rises above +2 SD or falls below −2 SD of the drug's profile (n = 2,848, 300, 1,405 and 544 pairs). **(e)** Ten drug classes against their target genes: median change of the target in units of the profile's SD, over compounds and cell lines (number in parentheses). Grey: no compound of the class with the target measured.